\documentclass[twocolumn,epjc3,a4paper]{svjour3}
\usepackage[numbers,sort&compress]{natbib}

\usepackage[utf8]{inputenc}
\usepackage[english]{babel}
\usepackage{amssymb,amsmath,amstext,amsbsy,amsopn}
\usepackage{bbm}
\usepackage{graphicx}
\usepackage{tabularx}
\usepackage{booktabs}
\usepackage{lmodern}
\usepackage{multirow}

\usepackage{listings}
\lstdefinestyle{fortranCode}{
	language=Fortran,
	basicstyle=\ttfamily\scriptsize,
	keywordstyle=\bfseries,
	commentstyle=\itshape,
	numbers=left,
	numberstyle=\tiny,
	numbersep=6pt,
	columns=fullflexible,
	keepspaces=true,
	breaklines=true,
	breakatwhitespace=false,
	showstringspaces=false,
	frame=single,
	tabsize=3
}

\usepackage{microtype}

\journalname{Eur. Phys. J. A}

\usepackage[
colorlinks=true,
linkcolor=blue,
citecolor=blue,
urlcolor=blue
]{hyperref}
\usepackage{orcidlink} % Has to be loaded after hyperref

\newcommand{\Qsq}{\ensuremath{Q^{2}}}

\newcommand{\twopi}{\ensuremath{2\pi}}

\begin{document}
\allowdisplaybreaks

\title{Polynomial search paths and one-dimensional polynomial minimization in a nonlinear fit}

\author{\mbox{Wulf  Kr\"umpelmann}\thanksref{add1,e1} \orcidlink{0009-0006-8745-4305}\and \nolinebreak[4]
\mbox{Yong-Hui Lin}\thanksref{add2,e2}\orcidlink{0000-0001-8800-9437} \and \nolinebreak[4]
\mbox{Ulf-G.~Mei{\ss}ner}\thanksref{add4,e3}\orcidlink{0000-0003-1254-442X} }

\thankstext{e1}{e-mail:~wulf.kruempelmann@gmail.com}
\thankstext{e2}{e-mail:~yonghuil@buaa.edu.cn}
\thankstext{e3}{e-mail:~meissner@hiskp.uni-bonn.de}

\institute
{Helmholtz-Institut f\"ur Strahlen- und Kernphysik, Universit\"at Bonn,
	D-53115 Bonn, Germany \label{add1}
	\and
	Peng Huanwu Collaborative Center for Research and Education, International Institute for Interdisciplinary
	and Frontiers, Beihang University, Beijing 100191, China\label{add2}
	\and
	Helmholtz-Institut f\"ur Strahlen- und Kernphysik, Bethe Center for Theoretical Physics and Cluster of Excellence - Color meets Flavor, Universit\"at Bonn,
	D-53115 Bonn, Germany \label{add4}
%	\and
%	Institute for Advanced Simulation (IAS-4), Forschungszentrum J\"ulich, D-52425 J\"ulich, Germany \label{add5}
}

\date{}
\maketitle

\begin{abstract}
A nonlinear fit can be difficult when the objective contains broad valleys and shallow secondary minima. This manuscript compares three search paths in parameter space---a straight negative-gradient path, a quadratic path, and a cubic path---combined with interval, parabolic, or quartic one-dimensional minimization. The polynomial path coefficients are obtained from finite-difference gradients at three small common relative perturbations of the current parameter vector. The quartic line minimizer samples five step lengths and refines each detected quartic minimum by a parabola through the three nearest sampled points; each proposed step is checked with the actual fit objective. A comparison is reported for a seven-parameter form-factor fit with four parameters varied and three held fixed in an  application using to determine the nucleon electromagentic form factors based on  a minimal Gari--Kr\"umpelmann model with an explicit two-meson continua across $N_{\mathrm{data}} = 1680$ experimental data points. Evaluated with CPU parallelization (about $8\times$ faster than serial CPU execution) within a $900\,\mathrm{s}$ wall-clock budget ($\approx 1.5 \times 10^5$ \texttt{FCN} calls) from an identical initial parameter vector $\mathbf{x}_0$, the straight path with parabolic minimization  produced the lowest new-code objective, $\chi^2_{\mathrm{reported}} = 1.73$ compared with $2.73$ from the legacy Levenberg--Marquardt  fit. This $36.7\%$ reduction in $\chi^2_{\mathrm{reported}}$ was obtained with about $14\%$ more \texttt{FCN} calls and $12\%$ more elapsed time. In the observed runs, higher-order curved paths sometimes descended faster per macro-step, but their nested finite-difference gradient evaluations reduced the number of macro-iterations within the evaluation budget. Their final objective values, $\chi^2_{\mathrm{reported}} \approx 2.61\text{--}2.88$, are consistent with premature trapping in local minima, although the present runs do not establish this as the cause.
\end{abstract}

\maketitle

%\tableofcontents

\section{Introduction}
\label{sec:introduction}

Many scientific fits are controlled by an expensive scalar objective, while gradients are unavailable or inconvenient to derive analytically. A common approach estimates a gradient, chooses a descent direction, and then minimizes the objective along a one-dimensional search path. Classical nonlinear optimization routines typically rely on straight search rays, such as steepest-descent or conjugate-gradient directions~\cite{FletcherReeves1964}, combined with derivative-free bracketing and successive parabolic interpolation along the line~\cite{Powell1964,Brent1973}, while safeguarded line searches impose conditions such as sufficient decrease and curvature control~\cite{MoreThuente1994}. These methods approximate the objective along a selected path; they do not, by themselves, change the path through the multidimensional parameter space.

The approach studied here separates these two choices. First, the parameter-space path is chosen to be linear, quadratic, or cubic in a scalar step variable. Second, one of three scalar minimizers searches along that path. The higher-order paths are motivated by the possibility that a curved parameter trajectory may follow a narrow or valley-shaped objective region more effectively than a straight gradient step. This is a working hypothesis, not a general convergence result.

The test application is a Kr\"umpelmann--Lin--Mei{\ss}ner (KLM) model fit  of the  nucleon electromagnetic form factors. The underlying physical ansatz is a minimal Gari--Kr\"umpelmann framework with  explicit two-meson continua across $1680$ experimental data points, as described in the associated form-factor work~\cite{Krumpelmann:2026mqr}. The present paper focuses on the optimization procedure and its computational efficiency for an expensive physical objective evaluated with CPU parallelization, rather than on a new determination of the physical form factors. For completeness, the model
is briefly reviewed in~\ref{app:model}.

\section{Objective and numerical gradient}

We define a \texttt{FCN} function, describing the $\chi^2$ of the fitting sample.
Here, we consider the differential cross section data from MAMI~\cite{A1:2013fsc} 
and PRad~\cite{Xiong:2019umf} as well as proton electric magnetic form factor 
data at higher momentum transfer, and the corresponding neutron form factors,
which is the data basis used in~~\cite{Krumpelmann:2026mqr}. The
pertinent $\chi^2_{\mathrm{reported}}$ is given by
\begin{equation}
	\chi^2_{\mathrm{reported}} =
	\frac{\chi^2_{\mathrm{scatt}} +\chi^2_{G_E/G_M}}
	{N_{\mathrm{scatt}}+N_{G_E/G_M}}
	 +10^{-5}\frac{\chi^2_{\mathrm{radii}}}{N_{\mathrm{radii}}}~,
	\label{eq:chi2_reported}
\end{equation}
with
\begin{equation}
	\chi^2_{\mathrm{scatt}} =
	\sum_{i=1}^{N_{\mathrm{scatt}}}
	\left(
	\frac{\sigma_i^{\mathrm{exp}}-\sigma_i^{\mathrm{th}}}
	{w_i\,\Delta\sigma_i}
	\right)^2,
\end{equation}
where
\begin{equation}
	w_i =
	\begin{cases}
		0.3, & 0.5 \leq p_i/(\mathrm{GeV}/c) \leq 1.0,\\
		1,   & \text{otherwise}.
	\end{cases}
\end{equation}
Here, $\chi^2_{\mathrm{scatt}}$, $\chi^2_{G_E/G_M}$, $\chi^2_{\mathrm{radii}}$ 
denote the sums of squared residuals normalized by the corresponding experimental
uncertainties. The quantities  $N_{\mathrm{scatt}}$,
$N_{G_E/G_M}$, and $N_{\mathrm{radii}}$ are  the corresponding number of data points. The weight
factors $w_i$ in the scattering data are used
to obtain a better overall description of the data as obtained e.g in~\cite{Krumpelmann:2026mqr}.
We also allow for the fit to obtain  the radii based on dispersion theory~\cite{Lin:2021xrc} in
terms of the last term in Eq.~\eqref{eq:chi2_reported}.
The radius contribution is weighted by $10^{-5}$, thus it contributes only very little to the
total $\chi^2$.

Let $F(\mathbf{x})$ be the scalar objective returned by the fit's \texttt{FCN} routine, with $\mathbf{x} \in \mathbb{R}^n$ denoting the vector of variables optimized by the routine.
For each optimized component $x_i$, the baseline gradient is evaluated by a one-sided finite difference,
\begin{eqnarray}
d_i(\mathbf{x}) &\simeq& \frac{F(\mathbf{x} + \delta_i \mathbf{e}_i) - F(\mathbf{x})}{\delta_i}, \nonumber\\
\delta_i &=& \max\bigl(10^{-5}|x_i|, 10^{-8}\bigr),
\label{eq:fd_grad}
\end{eqnarray}
with a backward step used when a forward step is unavailable. The descent vector is $\mathbf{g} = -\mathbf{d}$. Thus the linear search path is
\begin{equation}
\mathbf{x}(L) = \mathbf{x}_0 + \mathbf{g}L.
\label{eq:lin_path}
\end{equation}
The finite-difference step size is scaled to each parameter. Such scaling matters because finite differences balance truncation error against floating-point cancellation; general constructions for nonuniform grids and numerical differentiation are discussed by Fornberg and Ridders~\cite{Fornberg1988,Ridders1982}.

\section{Quadratic and cubic parameter-space paths}

\begin{figure*}[htbp]
\centering
\includegraphics[width=0.9\linewidth]{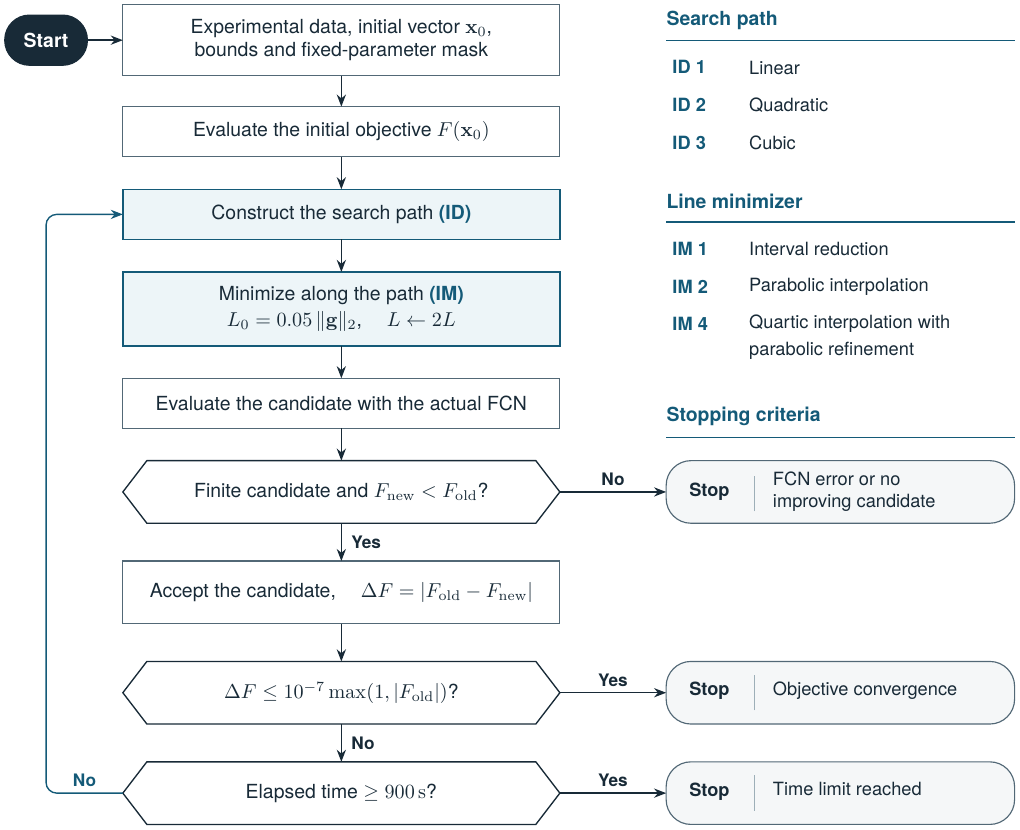}
\caption{Flow of the FIT\_C optimization. The path order (ID) and line minimizer (IM) are selected independently. After an improving candidate is accepted, the routine stops when $|\Delta F| \le 10^{-7}\max(1,|F_{\mathrm{old}}|)$, when no finite improving candidate is available, or when the 900-s time limit is reached.}
\label{fig:fit-flow}
\end{figure*}

The polynomial paths use finite-difference gradients at three common relative perturbations of the full current vector,
\begin{equation}
\mathbf{x}^{(k)} = \mathbf{x}_0(1 + k\eta), \qquad k = 0,1,2, \qquad \eta = 10^{-7}.
\label{eq:perturb}
\end{equation}
At each point, the gradient component $q_i^{(k)} = \partial F / \partial x_i|_{\mathbf{x}=\mathbf{x}^{(k)}}$ is estimated using Eq.~\eqref{eq:fd_grad}. A three-point quadratic fit in the perturbation coordinate gives
\begin{align}
g_i &= -q_i^{(0)}, \label{eq:coeff_g} \\
h_i &= -\frac{-3q_i^{(0)} + 4q_i^{(1)} - q_i^{(2)}}{2\eta}, \label{eq:coeff_h} \\
j_i &= -\frac{q_i^{(0)} - 2q_i^{(1)} + q_i^{(2)}}{\eta^2}. \label{eq:coeff_j}
\end{align}
The linear path (direction option \text{ID~1}) sets $h_i = j_i = 0$ and uses
\begin{equation}
x_i(L) = x_{0,i} + g_i L.
\end{equation}
The quadratic path (direction option \text{ID~2}) sets $j_i = 0$ and uses
\begin{equation}
x_i(L) = x_{0,i} + g_i L + \frac{1}{2} h_i L^2.
\label{eq:quad_path}
\end{equation}
The cubic path (\text{ID~3}) uses
\begin{equation}
x_i(L) = x_{0,i} + g_i L + \frac{1}{2} h_i L^2 + \frac{1}{6} j_i L^3.
\label{eq:cub_path}
\end{equation}
An important distinction is that $h_i$ and $j_i$ in this implementation are estimated from changes of the gradient under the common relative scaling in Eq.~\eqref{eq:perturb}. They are not formed from a full Hessian or from Hessian contractions along $\mathbf{g}$. The resulting paths are therefore finite-difference polynomial search paths, not exact Taylor trajectories of the objective along the descent direction. This definition is essential for interpreting the method and its limitations.
The outer perturbation $\eta = 10^{-7}$ is smaller than the inner relative finite-difference step $10^{-5}$. Because the outer coefficients involve differences between already approximated gradients, their sensitivity to roundoff and objective noise must be considered when interpreting higher-order path behavior.
We tested \(\eta=10^{-4}, 10^{-5}\), and \(10^{-7}\). No substantial differences in the final fit quality were observed. However, the numerical behavior also depended on the accuracy of the parabolic and quartic line minimization procedures. The sensitivity to \(\eta\) therefore cannot be fully separated from the sensitivity to the line minimization accuracy in the present tests.
The parabolic line minimizer determines the vertex analytically. The overall convergence criterion is based on the change in the objective function between successive iterations. The outer step size \(\eta\) is used exclusively for the higher-order paths and has no influence on ID 1/IM 2.
The corresponding flow chart is shown in Fig.~\ref{fig:fit-flow}.

\section{One-dimensional minimizers}
For any path $\mathbf{x}(L)$ selected by ID, the scalar objective is
$\Phi(L)=F(\mathcal{P}[\mathbf{x}(L)])$, where $\mathcal{P}$ restores
fixed parameters and enforces the bounds. The minimizer (IM) is
chosen independently of ID. All three methods use the initial step
\begin{equation}
L_0 = 0.05\,\|\mathbf{g}\|_2,
\label{eq:L0}
\end{equation}
and reuse $\Phi(0)$ in the common set of five samples
\begin{equation}
	(u_1,\ldots,u_5)=(0,1,2,4,8),\qquad y_i=\Phi(L_0u_i).\notag
\end{equation}
For IM~1 and IM~2, the best improving step $b$ and its neighbors
form a bracket $a<b<d$ with $\Phi_b\leq\min(\Phi_a,\Phi_d)$,
where $\Phi_t=\Phi(t)$. If $b=8L_0$, the search returns it directly.
If no sample improves on $\Phi(0)$, the first improving step $b$
found by halving $L_0$ gives the bracket $(0,b,2b)$.

The three minimizer settings are:
\begin{itemize}
    \item \textbf{IM 1, interval minimization:} a bracket is formed from geometrically spaced trial steps and then narrowed by interval reduction.
    The trial steps are
    \[
    L_- = a+\frac{d-a}{4},\qquad L_+ = d-\frac{d-a}{4}.
    \]
    If $\Phi(L_-)<\Phi_b$, the next triple is $(a,L_-,b)$.
    Otherwise, IM~1 tests $L_+$ and uses $(b,L_+,d)$ if
    $\Phi(L_+)<\Phi_b$. If neither trial improves on $b$, $L_+$ replaces
    $a$ when $L_+<b$ and $d$ otherwise.
    \item \textbf{IM 2, parabolic minimization:} a bracket is refined using parabolic interpolation of three scalar objective values.
    Let $r=b-a$, $s=d-b$, and $\Delta_t=\Phi_t-\Phi_b$ for $t=a,d$.
    The parabola through the three samples has its vertex at
    \[
    L_{\rm p}=b+\frac{s^2\Delta_a-r^2\Delta_d}{2D},
    \qquad D=s\Delta_a+r\Delta_d.
    \]
    For $|D|<10^{-30}$ or $L_{\rm p}\notin(a,d)$, IM~2 uses
    $(a+d)/2$. An improving trial replaces $b$ and the old $b$ becomes
    the opposite endpoint. Otherwise, the trial replaces the endpoint on its own side.
    \item \textbf{IM 4, quartic minimization:} five scalar values at $L = 0, L_0, 2L_0, 4L_0, 8L_0$ define a quartic interpolant. Detected local minima of that interpolant are refined by fitting a parabola through the three sampled points nearest each minimum. The parabolic vertex is evaluated with the actual \texttt{FCN}, and the lowest actual objective among the tested samples and candidates is retained. If the initial set provides no improvement, the step is reduced by repeated halving.
    For $u=L/L_0$, the five samples define the interpolant
    \[
    P_4(u)=\sum_{m=0}^{4}c_m u^m,\qquad
    P_4(u_i)=y_i,\quad i=1,\ldots,5.
    \]
    IM~4 scans 128 equal subintervals of $[0,8]$. In each $[v,w]$ with
    $P_4'(v)\leq0\leq P_4'(w)$, 60 bisection steps locate a candidate root $\hat u$ of
    $P_4'$. The nearest triple starts at the smallest index
    \[
    k_*\in\underset{k\in\{1,2,3\}}{\arg\min}
    \sum_{j=k}^{k+2}(u_j-\hat u)^2.
    \]
    A parabola $Q(u)=\alpha u^2+\beta u+\gamma$ interpolates these
    three samples. For $\alpha>0$, its vertex gives the trial step
    \[
    L_{\rm v}=L_0 u_{\rm v},\qquad u_{\rm v}=-\frac{\beta}{2\alpha}.
    \]
    IM~4 evaluates \texttt{FCN} at $L_{\rm v}$ only if
    $u_{\rm v}\in[u_{k_*},u_{k_*+2}]$. Let $\mathcal{V}$ collect these steps.
    The choice of step uses actual objective values,
    \[
    L_*\in\underset{L\in\{L_0u_i\}_{i=1}^{5}\,\cup\,\mathcal{V}}{\arg\min}
    \Phi(L).
    \]
    If $\Phi(L_*)=\Phi(0)$, IM~4 halves $L_0$ until the first decrease.
\end{itemize}
The polynomial direction and the one-dimensional minimizer are independent selection parameters. \text{ID~1/IM~2}, for example, means a straight gradient path minimized by parabolic interpolation. \text{IM~4} includes a local parabolic correction to quartic candidates; it is not a second, independent run of the complete \text{IM~2} routine. 

\section{Experimental setup}

The same Fortran driver provides the three path orders ($\mathrm{ID} \in \{1,2,3\}$) and the three minimizer settings ($\mathrm{IM} \in \{1,2,4\}$). It counts calls at the \texttt{FCN} interface and reports elapsed wall-clock time, objective value, and call count per iteration. The complete source code is listed in~\ref{app:source}. The fit uses seven model parameters: four are varied and three are held fixed, as defined in the KLM form-factor model~\cite{Krumpelmann:2026mqr}. The common initial values, parameter bounds, and fit status are listed in Table~\ref{tab:parameters}.

Each single \texttt{FCN} evaluation computes the theoretical nucleon electromagnetic form-factor predictions and residuals across $N_{\mathrm{data}} = 2000$ experimental data points. The experimental input includes the PRad measurements~\cite{Xiong:2019umf} and the MAMI/A1 cross-section data~\cite{A1:2013fsc}. The selection of points and their treatment follow Ref.~\cite{Krumpelmann:2026mqr}; the same FCN/model coding is used here, so the comparisons isolate the optimization procedures. {A difference is the $\chi^2$, where the error bars for higher energies are reduced by a factor of 2 to get a better approximation to the data, as there are much more low energy data, which dominate the fits otherwise.}  All fits reported here used CPU parallelization, which yielded an approximately $8\times$ speedup over serial CPU execution; the observed runtime corresponds to roughly $6\,\mathrm{ms}$ per \texttt{FCN} evaluation. We impose a wall-clock budget of $900\,\mathrm{s}$ per optimization run, corresponding to approximately $1.5 \times 10^5$ \texttt{FCN} evaluations. A run terminates either when the objective change falls below the implementation stopping tolerance or when the $900\,\mathrm{s}$ budget is reached.
All runs used the same initial vector $\mathbf{x}_0$, bounds, and finite-difference settings ($\delta_i$ from Eq.~\eqref{eq:fd_grad} and $\eta = 10^{-7}$). 
%Codes \texttt{111--113} denote IM~1 with ID~1--3, \texttt{121--123} denote IM~2, and \texttt{141--143} denote IM~4; \texttt{141a} and \texttt{141b} are independent runs. FCN counts are top-level evaluations; the LM count was corrected for the duplicate increment in both the \texttt{FCN} wrapper and \texttt{CHI}.

\begin{table}[!htbp]
\centering
\caption{Common starting values, bounds, and fit status. The status column follows the input convention: 1 = fixed, 0 = varied.}
\label{tab:parameters}
\begin{tabular}{lrrrr}
\hline\noalign{\smallskip}
Parameter & $x_{0,i}$ &  Status \\
\hline\noalign{\smallskip}
$\Lambda$ & 1.45 & fixed \\
$g_1^\omega$ & 1.00 & fixed \\
$g_2^\omega$ & 0.50 & fixed \\
$g_1^\pi$ & 0.60  & varied \\
$g_2^\pi$ & 2.30  & varied \\
$g_1^\phi$ & 0.52 & varied \\
$g_2^\phi$ & 0.63 & varied \\
\hline
\end{tabular}
\end{table}

\section{Results and discussion}

Table~\ref{tab:comparison} summarizes the runtime, total \texttt{FCN} evaluations, and final reported $\chi^2_{\mathrm{reported}}$ across all tested configurations from the common initial vector $\mathbf{x}_0$. Note that the LM count was corrected for the duplicate increment in both the \texttt{FCN} wrapper and \texttt{CHI}.

\begin{table}[!htbp]
\centering
\caption{Results for all method configurations from the common start vector. LM denotes the legacy Levenberg--Marquardt fit. All runs at 900~s reached the wall-clock limit; run ID~1/IM~2 stopped on the objective-change criterion. Runs ID~1/IM~4(A) and ID~1/IM~4(B) are independent.}
\label{tab:comparison}
\begin{tabular}{lccrrr}
\hline\noalign{\smallskip}
Runs & Time (s) & FCN calls & $\chi^2_{\mathrm{reported}}$ \\
\noalign{\smallskip}\hline\noalign{\smallskip}
LM baseline & 660 & 110322 & 2.73 \\
ID~1/IM~1 & 105 & 18954 & 2.42 \\
ID~2/IM~1 & 900 & 151593 & 2.61 \\
ID~3/IM~1 & 900 & 150401 & 2.77 \\
ID~1/IM~2 & 740 & 125780 & \textbf{1.73} \\
ID~2/IM~2 & 900 & 155512 & 2.68 \\
ID~3/IM~2 & 900 & 153076 & 2.77 \\
ID~1/IM~4(A) & 140 & 24235 & 2.73 \\
ID~1/IM~4(B) & 309 & 53191 & 2.67 \\
ID~2/IM~4 & 900 & 151994 & 2.64 \\
ID~3/IM~4 & 227 & 38999 & 2.88 \\
\noalign{\smallskip}\hline
\end{tabular}
\end{table}

The lowest reported objective among all runs is achieved by the straight path paired with parabolic minimization (\text{ID~1/IM~2}): $\chi^2_{\mathrm{reported}} = 1.73$. It reaches the objective-change stopping criterion after $740\,\mathrm{s}$ and $125{,}780$ \texttt{FCN} calls. Compared with the legacy Levenberg--Marquardt fit ($\chi^2_{\mathrm{reported}} = 2.73$ after $660\,\mathrm{s}$ and $110{,}322$ calls), \text{ID~1/IM~2} lowers the objective by $1.00$, or $36.7\%$ relative to the LM baseline, at a moderate computational overhead of $14\%$ more \texttt{FCN} evaluations and $12\%$ more elapsed time.
%\begin{samepage}
% Its output vector contained a leading formal placeholder that is no longer queried by the \texttt{FCN}; this entry is 
%omitted.
 The six effective entries were
\begin{eqnarray}
\mathbf{x}_{\mathrm{LM}}^{\mathrm{active}} &&=(1.43853048783257,\ 1.05289970869268,\nonumber\\
&&~~~-0.01923762699961484, 0.654006680006291,\nonumber\\
&& ~~~~ 2.38977578972644,\ 0.493761632028902).
\end{eqnarray}
Because the LM routine did not apply the four-variable selection used in the polynomial-search runs, its result is a reference from a different parameter-space setup, not a strictly dimension-matched benchmark.
%\end{samepage}
In contrast, none of the quadratic (\text{ID~2}) or cubic (\text{ID~3}) parameter-space paths improve upon \text{ID~1/IM~2}; their final values remain between $\chi^2_{\mathrm{reported}} = 2.61$ and $2.88$, with most runs exhausting the $900\,\mathrm{s}$ ($\approx 1.5 \times 10^5$ \texttt{FCN} calls) budget. Tracking the optimization behavior reveals three interacting mechanisms behind this outcome:
\begin{enumerate}
\item \textbf{Per-step evaluation overhead of higher-order paths:}
Constructing the quadratic and cubic path coefficients $(h_i, j_i)$ requires evaluating shifted finite-difference gradients at every macro-iteration. Consequently, a single macro-step of \text{ID~2/IM~4} consumes approximately $45$ \texttt{FCN} calls, whereas \text{ID~1/IM~2} requires only $8$ \texttt{FCN} calls per step, which is a $5.6\times$ per-step cost penalty. Within a fixed budget of $\approx 1.5 \times 10^5$ \texttt{FCN} calls, higher-order paths therefore execute substantially fewer macro-steps across parameter space than the linear baseline.
\item \textbf{Observed descent and apparent local trapping:}
In the observed early iterations, the higher-order curved paths (\text{ID~2, 3}) sometimes reduced the objective more rapidly per macro-step than the straight gradient path. However, their final values remained at $\chi^2_{\mathrm{reported}} \approx 2.607\text{--}2.88$. This is consistent with the trajectories entering secondary-minimum regions, but the available runs do not establish the mechanism. The less expensive straight-line steps of \text{ID~1/IM~2} ($8$ \texttt{FCN} calls/step) continued to lower the objective to $\chi^2_{\mathrm{reported}} = 1.73028$.
\item \textbf{Noise sensitivity of nested finite differences:}
Because the outer perturbation $\eta = 10^{-7}$ is smaller than the inner finite-difference step $\delta_i \sim 10^{-5}|x_i|$, roundoff and objective noise in the inner gradients are amplified in the outer differences $h_i$ and $j_i$ once the gradient norm decreases near a local basin.
\item \textbf{smoothing of the curve by using a parabellum:}
In model 1/2, we are using a parabellum to calculate the minimum in gradient direction. this curve smoothes the real function and allows the fitting process to jump over some local minima of the global surface.
\end{enumerate}

\subsection{Additional runs with a more open fit mask}
The original comparison in Table~\ref{tab:comparison} fixed $g_2^\omega$ in addition to $\Lambda$ and $g_1^\omega$. The additional runs reported here use the corrected mask: $\Lambda$ and $g_1^\omega$ are fixed, while $g_2^\omega$, $g_1^\pi$, $g_2^\pi$, $g_1^\phi$, and $g_2^\phi$ are varied. Their starting values and bounds are those in Table~\ref{tab:parameters}; only the status of $g_2^\omega$ changes. Table~\ref{tab:corrected_mask} records the new runs completed so far. The elapsed time for the ID~1/IM~2 run was not included in the reported output. The 900-s run with $\chi^2_{\mathrm{reported}} = 1.78$ used ID~2/IM~1. The ID~3/IM~2 run returned a non-finite objective at iteration 22, call 1,247; its last finite objective was 5.04 at 9.125 s. The ID~3/IM~4 run likewise returned a non-finite objective at iteration 21, call 751; its last finite objective was 5.31 at 6.098~s. 
\begin{table*}[!htbp]
\centering
\caption{Additional results with the corrected fit mask: $\Lambda$ and $g_1^\omega$ fixed; the remaining five parameters varied.}
\label{tab:corrected_mask}
\begin{tabular}{lrrrr}
\hline\noalign{\smallskip}
Configuration & Time (s) & FCN calls & $\chi^2_{\mathrm{reported}}$ & Stop \\
\noalign{\smallskip}\hline\noalign{\smallskip}
ID~1/IM~1 & 94 & 15,818 & 1.76 & tolerance \\
ID~1/IM~2 & 32 & 5,804 & 1.76 & tolerance \\
ID~2/IM~1 & 900.002 & 155,628 & 1.77 & time limit \\
ID~2/IM~2 & 900.005 & 154,798 & 1.77 & time limit \\
ID~3/IM~2 & --- & 1,247 & --- & non-finite FCN \\
ID~3/IM~4 & --- & 751 & --- & non-finite FCN \\
ID~1/IM~4 & 210.607 & 35,120 & 1.76 & tolerance \\
ID~2/IM~4 & 323.629 & 52,616 & 1.79 & tolerance \\
\noalign{\smallskip}\hline
\end{tabular}
\end{table*}
The finite end-of-run values of the five varied parameters are listed in Table~\ref{tab:corrected_parameters}. The ID~3/{IM~2} and ID~3/IM~4 runs are omitted because they terminated after non-finite FCN results.

The fully free fit using ID~1/IM~2 yielded
$\chi^2_{\mathrm{reported}}=1.004$.
The corresponding parameter set is listed in
Table~\ref{tab:free_fit}. The physical interpretation
and correlations between the fitted parameters will
be discussed in a separate publication.

\begin{table}[htbp]
	\centering
	\caption{Parameter values obtained with ID~1/IM~2
		for the fully free fit.}
	\label{tab:free_fit}
	\begin{tabular}{lr}
		\hline
		Parameter & Value \\
		\hline
		$\Lambda$        &  1.45    \\
		$g_1^\omega$     &  1.500   \\
		$g_2^\omega$     &  0.291   \\
		$g_1^\pi$        &  0.42755 \\
		$g_2^\pi$        &  2.486   \\
		$g_1^\phi$       &  1.030   \\
		$g_2^\phi$       & $-$3.121   \\
		\hline
		$\chi^2_{\mathrm{reported}}$ & 1.004 \\
		\hline
	\end{tabular}
\end{table}

\begin{table}[!htbp]
\centering
\caption{Final values for the varied parameters in the corrected-mask runs. The fixed parameters are $\Lambda=1.45$~GeV and $g_1^\omega=1.00$.}
\label{tab:corrected_parameters}
\scriptsize
\setlength{\tabcolsep}{3pt}
\begin{tabular}{lrrrrr}
\hline\noalign{\smallskip}
Configuration & $g_2^\omega$ & $g_1^\pi$ & $g_2^\pi$ & $g_1^\phi$ & $g_2^\phi$ \\
\noalign{\smallskip}\hline\noalign{\smallskip}
ID~1/IM~1 & $-0.123$ & 0.659 & 2.552 & 0.363 & 0.525 \\
ID~1/IM~2 (A) & $-0.127$ & 0.659 & 2.555 & 0.361 & 0.524 \\
ID~2/IM~1 & $-0.064$ & 0.664 & 2.499 & 0.376 & 0.538 \\
ID~2/IM~2 & $-0.072$ & 0.663 & 2.507 & 0.374 & 0.532 \\
ID~1/IM~4 & $-0.131$ & 0.659 & 2.558 & 0.360 & 0.524 \\
ID~2/IM~4 & $-0.041$ & 0.665 & 2.478 & 0.379 & 0.541 \\
%ID~1/IM~1 & $-0.12304435$ & 0.65945531 & 2.55163672 & 0.36300104 & 0.52474170 \\
%ID~1/IM~2 (A) & $-0.12710553$ & 0.65885616 & 2.55463593 & 0.36089074 & 0.52415266 \\
%ID~2/IM~1 & $-0.06395021$ & 0.66357231 & 2.49929631 & 0.37583160 & 0.53766749 \\
%ID~2/IM~2 & $-0.07207600$ & 0.66294055 & 2.50710613 & 0.37397974 & 0.53223314 \\
%ID~1/IM~4 & $-0.13086008$ & 0.65859758 & 2.55788733 & 0.36006650 & 0.52355689 \\
%ID~2/IM~4 & $-0.04099598$ & 0.66460998 & 2.47807550 & 0.37871663 & 0.54107032 \\
\noalign{\smallskip}\hline
\end{tabular}
\end{table}

\section{Limitations and outlook}
This work focuses on a single, realistic high-cost inverse problem ($1680$ experimental data points and seven model parameters, four varied and three held fixed) starting from a common initial vector $\mathbf{x}_0$. At the observed CPU-parallel cost of approximately $6\,\mathrm{ms}$ per \texttt{FCN} evaluation, exhaustive multi-start grid sweeps across all combinations remain computationally intensive.
The present results suggest a practical consideration for expensive nonlinear least-squares fits: higher-order polynomial search paths constructed via nested finite differences incur a heavy per-step evaluation cost ($45$ versus $8$ \texttt{FCN} calls/step) and may increase susceptibility to trapping in local minima. In these tests, cubic paths were also prone to excursions from the useful search region: the corrected-mask ID~3/IM~4 run returned a non-finite FCN value at iteration 21 (last finite $f=5.31$). This is consistent with overshoot from the cubic term, although the available runs do not establish a general failure rate or unique mechanism. Future extensions could investigate hybrid switching schedules---employing curved paths only during the very first macro-iterations before switching to \text{ID~1/IM~2}---as well as independent variation of the perturbation scales $(\delta_i, \eta)$ or analytic derivative blocks to eliminate nested finite-difference overhead. A GPU port remains possible but would require vectorizing the $\chi^2$ calculation; existing CPU parallelization alone would not suffice.

\section{Conclusion}

A unified Fortran optimization framework was used to compare straight, quadratic, and cubic parameter-space search paths (\text{ID~1, 2, 3}) paired with interval, parabolic, and quartic-plus-parabolic one-dimensional minimizers (\text{IM~1, 2, 4}) on a CPU-parallelized $2000$-point nucleon electromagnetic form-factor fit from a common start vector $\mathbf{x}_0$. The fit contains seven model parameters, four varied and three held fixed. Within a $900\,\mathrm{s}$ wall-clock budget ($\approx 1.5 \times 10^5$ \texttt{FCN} calls), the straight gradient path with parabolic minimization (\text{ID~1/IM~2}) reached $\chi^2_{\mathrm{reported}} = 1.73$ in 740~s ($125{,}780$ \texttt{FCN} calls). The Levenberg--Marquardt baseline reached $\chi^2_{\mathrm{reported}} = 2.73$ in 660~s ($110{,}322$ calls). Thus, the new method reduces the objective by $36.7\%$ at the cost of 80~s and 15,458 additional \texttt{FCN} evaluations. The higher-order paths used substantially more calls per step (about 45 for \text{ID~2/IM~4}, versus 8 for \text{ID~1/IM~2}) and ended at higher objective values in these runs. These results are specific to the tested fit and settings; they do not establish global convergence. Still, it will be useful to test this new method in other instances where non-linear fits are required, such as the J\"ulich-Bonn model of hadronic
interactions~\cite{Ronchen:2012eg}.

\section*{Acknowledgments}

The work of UGM was supported in part by Deutsche Forschungsgemeinschaft (DFG) under  Germany's Excellence Strategy -- EXC 3107 -- Project-ID~533766364,  by the CAS President's International Fellowship Initiative (PIFI) under Grant Nos. 2025PD0022 and by  the European Research Council (ERC) under the European Union's Horizon 2020 research
and innovation programme (EXOTIC, grant agreement No. 101018170).
The work of YHL was supported in part by the {National Natural Science Foundation of China} under Grant
No. W2543006.

%\onecolumn

\appendix
\section{Short recap of the minimal GK model with two-meson continua}
\label{app:model}

Here, we briefly review the modern form of the GK model developed in~\cite{Krumpelmann:2026mqr}. For all
details, we refer to that paper. The fundamental building blocks of the nucleons'  electromagnetic form factors
are the isoscalar ($S$)  and isovector ($V$) spectral functions, which in a minimal ansatz include the two-meson continua, namely the $\pi\pi$ continuum in the isovector case and the $K\bar K$ and $\pi\rho$ continua in the isoscalar form factors.
In this way, no explicit $\rho$ and $\phi$ mesons are required.
The basic idean of the model is thatbesides these vector meson couplings, there are
direct couplings of the photon to the quarks inside the nucleon, where these two
regimes are separateb some cutoff scale $\Lambda$. 
Consequently, the isovector and isoscalar form factors
take the form:
\begin{eqnarray}
F_1^V(\Qsq) &=& \left[
 g_{\twopi}^1\widehat F_{\twopi,1}^{\mathrm{disp}}(\Qsq)
 +\left(1-g_{\twopi}^1\right) \right]F_1^{\mathrm{int},V}(\Qsq).
\nonumber\\
F_2^V(\Qsq)&=&\left[
 g_{\twopi}^2\widehat F_{\twopi,2}^{\mathrm{disp}}(\Qsq)
 +\left(3.706-g_{\twopi}^2\right)
 \right] \nonumber\\
&\times& F_2^{\mathrm{int},V}(\Qsq).
\label{eq:isov}
\end{eqnarray}
\begin{eqnarray}
F_{1}^{S}(Q^2)&=&\Bigg[g_{\omega}^1\frac{M_{\omega}^{2}}{M_{\omega}^{2}+Q^2} +  g_{\phi}^1\left[F_{\pi\rho,1}(Q^2)
+F_{K\bar{K},1}(Q^2)\right] \nonumber\\
&+&\left(1-g_{\omega}^1-\tilde{g}_{\phi}^1\right)
 \Bigg]\,F_{1}^{\mathrm{int}}(Q^2)~, \nonumber\\
F_{2}^{S}(Q^2)&=&\Bigg[g_{\omega}^2\frac{M_{\omega}^{2}}{M_{\omega}^{2}+Q^2}
+g_{\phi}^2\left[F_{\pi\rho,2}(Q^2)+F_{K\bar{K},2}(Q^2)\right] \nonumber\\
&+&\left(-0.12-g_{\omega}^2-\tilde{g}_{\phi}^2\right)
\Bigg] F_{2}^{\mathrm{int}}(Q^2
\end{eqnarray}
with
\begin{align}
F_{1}^{\mathrm{int}}(\Qsq)
  &=\left(\frac{\Lambda^{2}}{\Lambda^{2}+\Qsq}\right)^{2},
\label{eq:F1-int}\\
F_{2}^{\mathrm{int}}(\Qsq)
  &=\left(\frac{\Lambda^{2}}{\Lambda^{2}+\Qsq}\right)^{3}~,
%    \left(\frac{\Lambda_{2}^{2}}{\Lambda_{2}^{2}+\Qsq}\right),
\label{eq:F2-int}
\end{align}
in terms of one separation scale $\Lambda$ to separate the coupling of the photon from the hadronic
and the quark part of the nucleon. The $g_X^{1,2}$ with $X \in (2\pi,\omega,\phi)$ are fit parameters,
and $\tilde{g}_{\phi}^i\equiv {g}_{\phi}^i\left[F_{\pi\rho,i}(0)+F_{K\bar{K},i}(0)\right]$. The isovector 
continuum is given in terms of $\widehat F_{\twopi}^{\mathrm{disp}}(\Qsq)$ where\-as $F_{\pi\rho}(Q^2), F_{K\bar{K}}(Q^2)$ represent the $\pi\rho, K\bar{K}$ continua. Thus, the model has seven fit parameters, namely six couplings
$g_X^{1,2}$  and the scale $\Lambda$. Note that in the original versions, two different scales where used for
$F_1^{\rm int}(Q^2)$ and $F_2^{\rm int}(Q^2)$, but it was found in~\cite{Krumpelmann:2026mqr} that one common
scale as given in Eqs.~(\ref{eq:F1-int},\ref{eq:F2-int})  is entirely sufficient.

\onecolumn
\section{Fortran implementation}
\label{app:source}
The complete free-form Fortran source for module \texttt{fit\_compare\_mod}, including the \texttt{FIT\_C} entry point, is reproduced below. It interfaces to the model objective through \texttt{FCN(X,F)}.
\begin{lstlisting}[style=fortranCode]
! Clean comparison driver for gradient and cubic-path fitting methods.
! The caller supplies FCN(X,F), bounds, and a fixed-parameter mask.
module fit_compare_mod
  use iso_fortran_env, only: int64
  use, intrinsic :: ieee_arithmetic, only: ieee_is_finite
  implicit none
  private
  integer, parameter :: dp=kind(1.0d0), npmax=15
  integer, parameter :: maxline=100
  real(dp), parameter :: timelimit=900.0_dp
  real(dp), parameter :: fdrel=1.0d-5, polyrel=1.0d-7
  real(dp), parameter :: stoptol=1.0d-7, linetol=1.0d-6

  type :: fit_state
     integer :: n=0, ncall=0
     integer :: iteration=0
     integer :: fixed(npmax)=0
     real(dp) :: lo(npmax)=0.0_dp, hi(npmax)=0.0_dp
     real(dp) :: xfix(npmax)=0.0_dp
     integer(int64) :: run_start=0_int64, clock_rate=0_int64
     logical :: timed_out=.false.
     logical :: numeric_error=.false.
  end type

  interface
     subroutine FCN(x,f)
       import dp
       real(dp), intent(in) :: x(*)
       real(dp), intent(out) :: f
     end subroutine FCN
  end interface

  public :: FIT_C
contains

  subroutine FIT_C(start,ext,n,ifix,xlo,xhi,idirection,iminimizer,ier,nfcn)
    integer, intent(in) :: n, ifix(*), idirection, iminimizer
    integer, intent(out) :: ier, nfcn
    real(dp), intent(in) :: start(*),xlo(*),xhi(*)
    real(dp), intent(out) :: ext(*)
    type(fit_state) :: c
    real(dp) :: x(npmax),g(npmax),h(npmax),jv(npmax),xn(npmax)
    real(dp) :: f,fn,step,gnorm,oldf,deltaf,tolf
    integer :: i,it,istat
    integer(int64) :: run_start,iter_start,clock_rate
    integer :: calls_before
    character(len=56) :: stop_reason

    ier=0
    nfcn=0
    if(n<1.or.n>npmax.or.(idirection<1.or.idirection>3).or. &
       (iminimizer/=1.and.iminimizer/=2.and.iminimizer/=4)) then
       ier=2
       return
    endif
    do i=1,n
       if(.not.ieee_is_finite(start(i)).or..not.ieee_is_finite(xlo(i)).or. &
          .not.ieee_is_finite(xhi(i))) then
          write(*,'(A,I3,A,ES24.16,A,ES24.16,A,ES24.16)') &
               'FIT_C input error at parameter ',i,' start=',start(i), &
               ' lower=',xlo(i),' upper=',xhi(i)
          ier=4
          ext(1:n)=start(1:n)
          return
       endif
       if(xlo(i)>xhi(i)) then
          write(*,'(A,I3,A,ES24.16,A,ES24.16)') &
               'FIT_C input error: lower bound exceeds upper bound at parameter ', &
               i,' lower=',xlo(i),' upper=',xhi(i)
          ier=2
          return
       endif
    enddo
    call system_clock(count=run_start,count_rate=clock_rate)
    c%n=n
    c%ncall=0
    c%iteration=0
    c%run_start=run_start
    c%clock_rate=clock_rate
    c%timed_out=.false.
    c%numeric_error=.false.
    do i=1,n
       c%fixed(i)=ifix(i)
       c%lo(i)=xlo(i)
       c%hi(i)=xhi(i)
       c%xfix(i)=start(i)
       x(i)=max(xlo(i),min(xhi(i),start(i)))
    enddo
    call EVAL_F(x,f,c)

    if(c%numeric_error) then
       ier=4
       write(*,'(A)') 'FIT_C stop: FCN returned a non-finite value or parameter.'
       ext(1:n)=x(1:n)
       nfcn=c%ncall
       return
    endif
    stop_reason='15-minute time limit reached'
    if(c%timed_out) then
       write(*,'(A,A)') 'FIT_C stop: ',trim(stop_reason)
       ext(1:n)=x(1:n)
       nfcn=c%ncall
       return
    endif
    it=0
    stop_reason='objective convergence reached'
    do
       it=it+1
       c%iteration=it
       call system_clock(count=iter_start)
       calls_before=c%ncall
       if(idirection==1) then
          call GRADIENT(x,g,f,c)
          g(1:n)=-g(1:n)
          h=0.0_dp
          jv=0.0_dp
       else
          call POLY_DIRECTION_COEFFICIENTS(x,g,h,jv,f,c)
          if(idirection==2) jv(1:n)=0.0_dp
       endif
       if(c%timed_out) then
          call PRINT_PROGRESS(it,f,c%ncall,calls_before,iter_start,run_start,clock_rate)
          stop_reason='15-minute time limit reached'
          exit
       endif
       if(c%numeric_error.or.any(.not.ieee_is_finite(g(1:n))).or. &
          any(.not.ieee_is_finite(h(1:n))).or.any(.not.ieee_is_finite(jv(1:n)))) then
          call PRINT_PROGRESS(it,f,c%ncall,calls_before,iter_start,run_start,clock_rate)
          if(c%numeric_error) then
             stop_reason='FCN returned a non-finite value or parameter'
             write(*,'(A)') 'FIT_C error: FCN evaluation failed during derivative calculation.'
          else
             stop_reason='non-finite gradient or polynomial coefficient'
             call REPORT_NONFINITE('gradient g',g,n)
             call REPORT_NONFINITE('coefficient h',h,n)
             call REPORT_NONFINITE('coefficient j',jv,n)
          endif
          ier=4
          exit
       endif
       gnorm=sqrt(sum(g(1:n)*g(1:n)))
       if(.not.ieee_is_finite(gnorm)) then
          call PRINT_PROGRESS(it,f,c%ncall,calls_before,iter_start,run_start,clock_rate)
          stop_reason='non-finite gradient norm'
          write(*,'(A,ES24.16)') 'FIT_C error: gradient norm=',gnorm
          call REPORT_NONFINITE('gradient g',g,n)
          ier=4
          exit
       endif
       if(gnorm<=tiny(gnorm)) then
          call PRINT_PROGRESS(it,f,c%ncall,calls_before,iter_start,run_start,clock_rate)
          stop_reason='gradient norm is numerically zero'
          write(*,'(A,ES24.16)') 'FIT_C gradient norm=',gnorm
          exit
       endif
       step=0.01_dp*gnorm
       step=5.0_dp*step
       if(.not.ieee_is_finite(step)) then
          call PRINT_PROGRESS(it,f,c%ncall,calls_before,iter_start,run_start,clock_rate)
          stop_reason='non-finite initial lambda'
          write(*,'(A,ES24.16,A,ES24.16)') &
               'FIT_C error: gradient norm=',gnorm,' initial lambda=',step
          ier=4
          exit
       endif
       if(step<=1.0d-14) step=1.0d-14
       call LINE_MINIMUM(x,g,h,jv,f,step,iminimizer,xn,fn,c,istat)
       if(c%timed_out) then
          call PRINT_PROGRESS(it,f,c%ncall,calls_before,iter_start,run_start,clock_rate)
          stop_reason='15-minute time limit reached'
          exit
       endif
       if(c%numeric_error.or..not.ieee_is_finite(fn).or. &
          any(.not.ieee_is_finite(xn(1:n)))) then
          call PRINT_PROGRESS(it,f,c%ncall,calls_before,iter_start,run_start,clock_rate)
          stop_reason='non-finite line-search result'
          write(*,'(A,ES24.16,A,ES24.16)') &
               'FIT_C error: current f=',f,' candidate f=',fn
          call REPORT_NONFINITE('candidate parameters',xn,n)
          ier=4
          exit
       endif
       if(istat/=0) then
          call PRINT_PROGRESS(it,f,c%ncall,calls_before,iter_start,run_start,clock_rate)
          stop_reason='line minimizer returned a failure status'
          write(*,'(A,I4,A,ES24.16,A,ES24.16)') &
               'FIT_C line status=',istat,' current f=',f,' candidate f=',fn
          exit
       endif
       if(fn>=f) then
          call PRINT_PROGRESS(it,f,c%ncall,calls_before,iter_start,run_start,clock_rate)
          stop_reason='no tested point reduced the objective'
          write(*,'(A,ES24.16,A,ES24.16)') &
               'FIT_C current f=',f,' candidate f=',fn
          exit
       endif
       oldf=f
       x(1:n)=xn(1:n)
       f=fn
       call PRINT_PROGRESS(it,f,c%ncall,calls_before,iter_start,run_start,clock_rate)
       deltaf=abs(oldf-f)
       tolf=stoptol*max(1.0_dp,abs(oldf))
       if(deltaf<=tolf) then
          stop_reason='objective change is below convergence tolerance'
          write(*,'(A,ES24.16,A,ES24.16)') &
               'FIT_C |delta f|=',deltaf,' tolerance=',tolf
          exit
       endif
    enddo
    write(*,'(A,A)') 'FIT_C stop: ',trim(stop_reason)
    ext(1:n)=x(1:n)
    nfcn=c%ncall
  end subroutine FIT_C

  subroutine PRINT_PROGRESS(iter,f,ncalls,calls_before,iter_start,run_start,clock_rate)
    integer, intent(in) :: iter,ncalls,calls_before
    real(dp), intent(in) :: f
    integer(int64), intent(in) :: iter_start,run_start,clock_rate
    integer(int64) :: clock_now
    real(dp) :: iter_seconds,total_seconds

    call system_clock(count=clock_now)
    iter_seconds=0.0_dp
    total_seconds=0.0_dp
    if(clock_rate>0_int64) then
       iter_seconds=real(clock_now-iter_start,dp)/real(clock_rate,dp)
       total_seconds=real(clock_now-run_start,dp)/real(clock_rate,dp)
    endif
    write(*,'(A,I4,A,F10.3,A,F10.3,A,ES24.16,A,I8)') &
         'FIT_C iter=',iter,'  dt=',iter_seconds,' s  total=', &
         total_seconds,' s  f=',f,'  FCN=',ncalls-calls_before
  end subroutine PRINT_PROGRESS

  subroutine REPORT_NONFINITE(label,values,n)
    character(len=*), intent(in) :: label
    real(dp), intent(in) :: values(*)
    integer, intent(in) :: n
    integer :: i
    do i=1,n
       if(.not.ieee_is_finite(values(i))) then
          write(*,'(A,A,A,I3,A,ES24.16)') &
               'FIT_C non-finite ',trim(label),'(',i,')=',values(i)
       endif
    enddo
  end subroutine REPORT_NONFINITE

  subroutine EVAL_F(xin,f,c)
    real(dp), intent(in) :: xin(*)
    real(dp), intent(out) :: f
    type(fit_state), intent(inout) :: c
    real(dp) :: x(npmax)
    integer(int64) :: clock_now
    integer :: i
    do i=1,c%n
       if(c%fixed(i)==1) then
          x(i)=c%xfix(i)
       else
          if(.not.ieee_is_finite(xin(i))) then
             c%numeric_error=.true.
             f=huge(f)
             write(*,'(A,I4,A,I3,A,ES24.16)') &
                  'FIT_C error: non-finite input to FCN at iteration ', &
                  c%iteration,' parameter ',i,' value=',xin(i)
             return
          endif
          x(i)=max(c%lo(i),min(c%hi(i),xin(i)))
       endif
    enddo
    if(any(.not.ieee_is_finite(x(1:c%n)))) then
       c%numeric_error=.true.
       f=huge(f)
       write(*,'(A,I4)') 'FIT_C error: non-finite parameter after bounds at iteration ', &
            c%iteration
       call REPORT_NONFINITE('clipped parameter vector',x,c%n)
       return
    endif
    if(c%timed_out.or.c%numeric_error) then
       f=huge(f)
       return
    endif
    call system_clock(count=clock_now)
    if(c%clock_rate>0_int64) then
       if(real(clock_now-c%run_start,dp)/real(c%clock_rate,dp)>=timelimit) then
          c%timed_out=.true.
          f=huge(f)
          return
       endif
    endif
    call FCN(x,f)
    c%ncall=c%ncall+1
    if(.not.ieee_is_finite(f)) then
       c%numeric_error=.true.
       write(*,'(A,I4,A,I8,A,ES24.16)') &
            'FIT_C error: FCN returned NaN/Inf at iteration ', &
            c%iteration,' call ',c%ncall,' f=',f
       call PRINT_PARAMETER_VECTOR(x,c%n)
       return
    endif
    call system_clock(count=clock_now)
    if(c%clock_rate>0_int64) then
       if(real(clock_now-c%run_start,dp)/real(c%clock_rate,dp)>=timelimit) &
            c%timed_out=.true.
    endif
  end subroutine EVAL_F

  subroutine PRINT_PARAMETER_VECTOR(x,n)
    real(dp), intent(in) :: x(*)
    integer, intent(in) :: n
    integer :: i
    write(*,'(A)') 'FIT_C FCN input parameters:'
    do i=1,n
       write(*,'(A,I3,A,ES24.16)') '  x(',i,')=',x(i)
    enddo
  end subroutine PRINT_PARAMETER_VECTOR

  subroutine GRADIENT(x,g,f0,c)
    real(dp), intent(in) :: x(*)
    real(dp), intent(out) :: g(*)
    real(dp), intent(in) :: f0
    type(fit_state), intent(inout) :: c
    real(dp) :: xp(npmax),fp,delta
    integer :: i
    g(1:c%n)=0.0_dp
    do i=1,c%n
       if(c%fixed(i)==1) cycle
       delta=max(fdrel*abs(x(i)),1.0d-8)
       xp(1:c%n)=x(1:c%n)
       xp(i)=min(c%hi(i),x(i)+delta)
       if(xp(i)==x(i)) xp(i)=max(c%lo(i),x(i)-delta)
       if(xp(i)==x(i)) cycle
       call EVAL_F(xp,fp,c)
       g(i)=(fp-f0)/(xp(i)-x(i))
    enddo
  end subroutine GRADIENT

  subroutine POLY_DIRECTION_COEFFICIENTS(x,g,h,jv,fbase,c)
    real(dp), intent(in) :: x(*)
    real(dp), intent(out) :: g(*),h(*),jv(*)
    real(dp), intent(in) :: fbase
    type(fit_state), intent(inout) :: c
    real(dp) :: u(3),gv(npmax,3),xs(npmax),eps,fxs
    integer :: k,i
    eps=polyrel
    u=(/0.0_dp,1.0_dp,2.0_dp/)
    do k=1,3
       xs(1:c%n)=x(1:c%n)*(1.0_dp+u(k)*eps)
       if(k==1) then
          fxs=fbase
       else
          call EVAL_F(xs,fxs,c)
       endif
       call GRADIENT(xs,gv(1:c%n,k),fxs,c)
    enddo
    do i=1,c%n
       g(i)=-gv(i,1)
       h(i)=-(-3.0_dp*gv(i,1)+4.0_dp*gv(i,2)-gv(i,3)) &
            /(2.0_dp*eps)
       jv(i)=-(gv(i,1)-2.0_dp*gv(i,2)+gv(i,3))/(eps*eps)
       if(c%fixed(i)==1) then
          g(i)=0.0_dp
          h(i)=0.0_dp
          jv(i)=0.0_dp
       endif
    enddo
  end subroutine POLY_DIRECTION_COEFFICIENTS

  subroutine POLY4_COEF(u,y,b)
    real(dp), intent(in) :: u(5),y(5)
    real(dp), intent(out) :: b(0:4)
    real(dp) :: a(5,6),fac,tmp
    integer :: i,k,r
    do i=1,5
       a(i,1)=1.0_dp
       do k=2,5
          a(i,k)=a(i,k-1)*u(i)
       enddo
       a(i,6)=y(i)
    enddo
    do k=1,5
       r=k
       do i=k+1,5
          if(abs(a(i,k))>abs(a(r,k))) r=i
       enddo
       if(r/=k) then
          do i=k,6
             tmp=a(k,i); a(k,i)=a(r,i); a(r,i)=tmp
          enddo
       endif
       if(abs(a(k,k))<tiny(1.0_dp)) then
          b=0.0_dp; return
       endif
       fac=a(k,k)
       a(k,k:6)=a(k,k:6)/fac
       do i=1,5
          if(i==k) cycle
          fac=a(i,k)
          a(i,k:6)=a(i,k:6)-fac*a(k,k:6)
       enddo
    enddo
    b(0:4)=a(:,6)
  end subroutine POLY4_COEF

  subroutine PATH_POINT(x0,g,h,jv,l,x)
    real(dp), intent(in) :: x0(*),g(*),h(*),jv(*),l
    real(dp), intent(out) :: x(*)
    integer :: i
    do i=1,npmax
       x(i)=x0(i)+g(i)*l+0.5_dp*h(i)*l*l+jv(i)*l*l*l/6.0_dp
    enddo
  end subroutine PATH_POINT

  subroutine PARABOLA_VERTEX_NEAR(u,y,center,vertex,ok)
    real(dp), intent(in) :: u(5),y(5),center
    real(dp), intent(out) :: vertex
    logical, intent(out) :: ok
    real(dp) :: score,best_score,s12,s23,a2,a1
    integer :: k,best_k
    best_score=huge(best_score)
    best_k=0
    do k=1,3
       score=sum((u(k:k+2)-center)**2)
       if(score<best_score) then
          best_score=score
          best_k=k
       endif
    enddo
    ok=.false.
    vertex=center
    if(best_k==0) return
    s12=(y(best_k+1)-y(best_k))/(u(best_k+1)-u(best_k))
    s23=(y(best_k+2)-y(best_k+1))/(u(best_k+2)-u(best_k+1))
    a2=(s23-s12)/(u(best_k+2)-u(best_k))
    if(.not.ieee_is_finite(a2).or.a2<=tiny(a2)) return
    a1=s12-a2*(u(best_k)+u(best_k+1))
    vertex=-a1/(2.0_dp*a2)
    if(.not.ieee_is_finite(vertex)) return
    ok=vertex>=u(best_k).and.vertex<=u(best_k+2)
  end subroutine PARABOLA_VERTEX_NEAR

  subroutine LINE_MINIMUM(x0,g,h,jv,f0,step,method,xbest,fbest,c,istat)
    real(dp), intent(in) :: x0(*),g(*),h(*),jv(*),f0,step
    integer, intent(in) :: method
    real(dp), intent(out) :: xbest(*),fbest
    type(fit_state), intent(inout) :: c
    integer, intent(out) :: istat
    real(dp) :: l(5),fv(5),xt(npmax),a,b,d,fa,fb,fd,fc,mid,right_l,right_f
    real(dp) :: q1,q2,q3,den,lv,fl,ft,coef(0:4),u(5),der0,der1
    real(dp) :: root_u,prev_root,parab_u,prev_l
    integer :: k,it
    logical :: have_prev,have_prev_l,parab_ok
    istat=0
    l(1)=0.0_dp; fv(1)=f0
    do k=2,5
       l(k)=step*2.0_dp**(k-2)
       call PATH_POINT(x0,g,h,jv,l(k),xt)
       call EVAL_F(xt,fv(k),c)
    enddo
    if(method==4) then
       u=l(1:5)/step
       call POLY4_COEF(u,fv,coef)
       xbest(1:c%n)=x0(1:c%n); fbest=f0
       do k=2,5
          if(fv(k)<fbest) then
             call PATH_POINT(x0,g,h,jv,l(k),xt)
             xbest(1:c%n)=xt(1:c%n)
             fbest=fv(k)
          endif
       enddo
       have_prev=.false.
       have_prev_l=.false.
       do k=1,128
          a=8.0_dp*real(k-1,dp)/128.0_dp
          b=8.0_dp*real(k,dp)/128.0_dp
          der0=coef(1)+2*coef(2)*a+3*coef(3)*a*a+4*coef(4)*a**3
          der1=coef(1)+2*coef(2)*b+3*coef(3)*b*b &
               +4*coef(4)*b**3
          if(der0<=0.0_dp.and.der1>=0.0_dp) then
             do it=1,60
                mid=0.5_dp*(a+b)
                der1=coef(1)+2*coef(2)*mid+3*coef(3)*mid*mid+4*coef(4)*mid**3
                if(der1>0.0_dp) then
                   b=mid
                else
                   a=mid
                endif
             enddo
             root_u=0.5_dp*(a+b)
             if(have_prev) then
                if(abs(root_u-prev_root)<=1.0d-12) cycle
             endif
             prev_root=root_u
             have_prev=.true.
             call PARABOLA_VERTEX_NEAR(u,fv,root_u,parab_u,parab_ok)
             if(.not.parab_ok) cycle
             lv=parab_u*step
             if(have_prev_l) then
                if(abs(lv-prev_l)<=1.0d-12*max(1.0_dp,abs(lv))) cycle
             endif
             prev_l=lv
             have_prev_l=.true.
             call PATH_POINT(x0,g,h,jv,lv,xt)
             call EVAL_F(xt,fl,c)
             if(fl<fbest) then
                fbest=fl; xbest(1:c%n)=xt(1:c%n)
             endif
          endif
       enddo
       if(fbest>=f0) then
          do it=1,24
             lv=step*0.5_dp**it
             call PATH_POINT(x0,g,h,jv,lv,xt)
             call EVAL_F(xt,fl,c)
             if(fl<f0) then
                fbest=fl
                xbest(1:c%n)=xt(1:c%n)
                exit
             endif
          enddo
       endif
       return
    endif

    ! Bracket around the best geometric sample. If none improves f0,
    ! backtrack from the first step before declaring the line search failed.
    k=2
    do it=3,5
       if(fv(it)<fv(k)) k=it
    enddo
    if(fv(k)>=f0) then
       right_l=l(2)
       right_f=fv(2)
       istat=1
       do it=1,24
          lv=0.5_dp*right_l
          call PATH_POINT(x0,g,h,jv,lv,xt)
          call EVAL_F(xt,fl,c)
          if(fl<f0) then
             a=0.0_dp; fa=f0
             b=lv; fb=fl
             d=right_l; fd=right_f
             istat=0
             exit
          endif
          right_l=lv
          right_f=fl
       enddo
       if(istat/=0) then
          xbest(1:c%n)=x0(1:c%n)
          fbest=f0
          return
       endif
    else if(k==5) then
       xbest(1:c%n)=xt(1:c%n); fbest=fv(5); return
    else
       a=l(k-1); b=l(k); d=l(k+1)
       fa=fv(k-1); fb=fv(k); fd=fv(k+1)
    endif
    if(method==1) then
       do it=1,maxline
          if(abs(d-a)<=linetol*max(1.0_dp,abs(b))) exit
          mid=0.5_dp*(a+d)
          lv=0.5_dp*(a+mid)
          call PATH_POINT(x0,g,h,jv,lv,xt); call EVAL_F(xt,fl,c)
          if(fl<fb) then
             d=b; fd=fb; b=lv; fb=fl
          else
             lv=0.5_dp*(mid+d)
             call PATH_POINT(x0,g,h,jv,lv,xt); call EVAL_F(xt,fl,c)
             if(fl<fb) then
                a=b; fa=fb; b=lv; fb=fl
             else
                if(lv< b) then
                   a=lv; fa=fl
                else
                   d=lv; fd=fl
                endif
             endif
          endif
       enddo
       lv=b; fbest=fb
    else
       do it=1,maxline
          if(abs(d-a)<=linetol*max(1.0_dp,abs(b))) exit
          den=(b-a)*(fb-fd)-(b-d)*(fb-fa)
          if(abs(den)<1.0d-30) then
             lv=0.5_dp*(a+d)
          else
             lv=b-0.5_dp*((b-a)**2*(fb-fd)-(b-d)**2*(fb-fa))/den
             if(lv<=a.or.lv>=d) lv=0.5_dp*(a+d)
          endif
          call PATH_POINT(x0,g,h,jv,lv,xt); call EVAL_F(xt,fl,c)
          if(lv<b) then
             if(fl<fb) then
                d=b; fd=fb; b=lv; fb=fl
             else
                a=lv; fa=fl
             endif
          else
             if(fl<fb) then
                a=b; fa=fb; b=lv; fb=fl
             else
                d=lv; fd=fl
             endif
          endif
       enddo
       lv=b; fbest=fb
    endif
    call PATH_POINT(x0,g,h,jv,lv,xbest)
  end subroutine LINE_MINIMUM
end module fit_compare_mod
\end{lstlisting}
\twocolumn

\end{document}